\documentclass[11pt,a4paper]{article}
\usepackage[top=23mm,bottom=23mm,left=25mm,right=25mm]{geometry}
\usepackage[T1]{fontenc}
\usepackage[utf8]{inputenc}
\usepackage{lmodern}
\usepackage{amsmath,amssymb,amsthm,booktabs,array,enumitem}
\usepackage{xcolor,tikz,float}
\usetikzlibrary{arrows.meta,positioning}
\usepackage[hidelinks]{hyperref}
\usepackage{microtype}
\definecolor{navy}{HTML}{234A70}
\definecolor{unitblue}{HTML}{DCEAF6}
\definecolor{controlgold}{HTML}{F5E3BC}
\definecolor{accent}{HTML}{B66C21}
\definecolor{green}{HTML}{287A5A}
\newtheorem{theorem}{Theorem}
\newtheorem{lemma}[theorem]{Lemma}
\newtheorem{corollary}[theorem]{Corollary}
\newtheorem{proposition}[theorem]{Proposition}
\theoremstyle{definition}
\newtheorem{definition}[theorem]{Definition}
\newtheorem{example}[theorem]{Example}
\newcommand{\N}{\mathbb N}
\newcommand{\K}{\mathcal K}
\newcommand{\Sw}{\mathcal S}
\newcommand{\Au}{\mathcal A}
\newcommand{\clean}[3]{[\,#1;\,#2,#3\,]}
\newcommand{\ADD}{\mathrm{ADD}}
\newcommand{\SUB}{\mathrm{SUB}}
\newcommand{\OUT}{\mathrm{OUT}}
\newcommand{\lam}{\lambda}
\newcommand{\trap}{\#}
\newcommand{\Step}{\Longrightarrow}
\newcommand{\nxt}{\mathrm{next}}
\newcommand{\add}{\mathrm{add}}
\newcommand{\exits}{\mathrm{exit}}
\newcommand{\inwords}[1]{\par\smallskip
  \emph{In words.} #1\par\smallskip}
\makeatletter
\newcommand{\sectionprefix}{}
\renewcommand{\@seccntformat}[1]{%
  \ifcsname #1prefix\endcsname\csname #1prefix\endcsname\fi
  \csname the#1\endcsname\quad}
\makeatother
\title{Computing with Simple Purely Catalytic P Systems\\
	with Two Catalysts}
\author{
\Large{Rudolf Freund$^{1}$, Sergey Verlan$^{2}$, Artiom Alhazov$^{3}$, 
and Sergiu Ivanov$^{4}$}\\[0.6em]
$^{1}$Faculty of Informatics, TU Wien, 
Favoritenstra\ss e 9--11, 1040 Wien, Austria\\
\tt{rudi@emcc.at}\\[0.3em]
$^{2}$LACL, Univ. Paris Est Creteil, 
61, av. G\'en\'eral de Gaulle, 94010 Creteil, France\\
\tt{verlan@u-pec.fr}\\[0.3em]
$^{3}$Moldova State University, \\
Vladimir Andrunachievici Institute of Mathematics and Computer Science\\
Academiei 5, Chi\textcommabelow{s}in\u au, MD-2028, Moldova\\
\tt{artiom@math.md}\\[0.3em]
$^{4}$IBISC, Universit\'e Paris-Saclay, 23, 
boulevard de France, \\91020 \'Evry-Courcouronnes, France\\
\tt{sergiu.ivanov@univ-evry.fr}
}

\date{Manuscript, December 30, 2026}

\begin{document}

\maketitle


\begin{abstract}
We consider simple purely catalytic P systems, i.e., purely catalytic P 
systems with only one membrane region, with \emph{two} catalysts, 
working in the maximally parallel derivation mode, as computing devices: 
the input is given by the numbers of copies of input objects representing 
the input vector, and the output vectors are given by the numbers of copies 
of terminal objects at the end of a halting computation. 
We show that for all $d$ and $k$, every recursively enumerable relation 
between input vectors in $\N^d$ and output vectors in $\N^k$ is 
computed by such a system, in particular every partial recursive function. 
As special cases, two catalysts are sufficient for accepting every 
recursively enumerable set of vectors, independently of the dimension 
of the vectors, and for generating every such set. The proof uses a direct
simulation of register machines. Along the intended schedule, the number
of steps for one instruction is bounded linearly in the input size plus
the number of instructions already executed. The main idea is that 
objects of different kinds are recognized by the order in which they need 
the two catalysts. Geometrically, each kind has its own route in the plane, 
and all routes lead to the same point.
\medskip


\end{abstract}


\section{Introduction}


Catalytic P systems belong to the original model of membrane computing 
introduced by Gheorghe P\u{a}un \cite{paun}. An overview of the results 
available ten years after the start of the field was collected in the 
handbook~\cite{handMC}, including the main results for catalytic and 
purely catalytic P systems.

A P system is called \emph{simple} if it has only one membrane region. 
In a purely catalytic P system, every rule has the form $ca\to cv$: 
an object~$a$ can evolve only together with a catalyst~$c$, which itself 
is not changed. With only two catalysts, at most two objects evolve in 
one step. The question whether two catalysts in simple P systems 
working in the maximally parallel derivation mode are sufficient for 
obtaining computational completeness has been open until now. 
On the other hand, for several other variants of derivation modes, 
such results could already be obtained, for example, see 
\cite{FOP,Alhazovetal2022_Cat0,overview}.

For accepting systems, the previously known number of catalysts 
increases with the dimension: for vectors in $\N^d$, $d+2$ catalysts 
are used in the catalytic case and $d+3$ in the purely catalytic 
case~\cite{FKOS,overview}; with additional control mechanisms 
fewer catalysts are sufficient \cite{FOP}. For catalytic P systems, 
where non-cooperative rules are allowed as well, Sos\'{\i}k \cite{sosik} 
has recently achieved a breakthrough: already one catalyst is 
sufficient for generating every recursively enumerable set of vectors, 
and he sketches how to extend this result to accepting systems and 
to functions. As his proof depends on non-cooperative rules, the case 
of purely catalytic P systems with two catalysts remained open there. 
A direct simulation of register machines by catalytic P systems with 
one catalyst is given in \cite{cat1}, also based on the sweep machines 
introduced in Section~\ref{sec:sweep}.

In this paper we now show that two catalysts are already sufficient 
to obtain computational completeness in simple P systems working 
in the maximally parallel derivation mode without any additional 
ingredients, i.e., we are going to prove the following:


\begin{theorem}\label{thm:main}
Let $d,k\ge0$ and let $S\subseteq\N^{d}\times\N^{k}$ be a 
recursively enumerable relation. Then there is a simple purely 
catalytic P system with two catalysts which, working in the 
maximally parallel derivation mode, computes $S$: 
for every input $m\in\N^d$, the results of the halting 
computations on $m$ are exactly the vectors $n\in\N^k$ 
with $(m,n)\in S$.
\end{theorem}

If $S$ is a partial recursive function $f$, then every halting 
computation on input $m$ yields $f(m)$, and there is no 
halting computation if $f(m)$ is undefined. For $k=0$ we obtain 
accepting systems and for $d=0$ generating systems, see 
Section~\ref{sec:cons}.

\paragraph{Development of this paper.} 
We first started with trying to find a simple purely catalytic P 
system with two catalysts which, working in the maximally parallel 
derivation mode, generates the powers of two. 
A solution to this problem is shown in Appendix A.

Based on this result, the construction was generalized to the generation 
of arbitrary recursively enumerable sets of vectors of natural numbers, 
see Appendix B, where the ideas of the construction are explained, 
yet without giving a proof. The construction in Appendix B stores 
the working registers of a register machine in one number, encoded 
by prime factors. 
\medskip

The new construction, which uses a new model called 
\emph{sweep machines}, is based on the following ideas.

\begin{itemize}[nosep]
\item \emph{Recognizing kinds by the order of steps.} The control 
object never touches the other objects. It only determines in which 
steps which catalyst is free. We give each kind its own order in which 
it needs the two catalysts. If the control object offers exactly this order, 
then only an object of this kind can use the offer completely, and any 
other choice leaves unfinished work forever.

\item \emph{Subtracting by adding.} A register is represented by the 
difference of the numbers of objects of two kinds. So a decrement 
also adds an object, and the zero test becomes a comparison of two 
numbers.
\end{itemize}


\paragraph{Structure of the paper.} The notions and definitions needed 
to keep this paper self-contained are given in Section~\ref{sec:prelim}. 
In Section~\ref{sec:sweep} we introduce sweep machines, a simple 
model which separates the programming from the synchronization of 
the catalysts, and show that they can simulate register machines. 
Section~\ref{sec:system} then describes the construction of a P system 
for a sweep machine; its correctness is proved in Section~\ref{sec:proof}. 
Consequences of the main theorem are exhibited 
in~Section~\ref{sec:cons}, and Section~\ref{sec:concl} concludes the 
paper. 


\section{Preliminaries}\label{sec:prelim}


$\N$ denotes the set of non-negative integers. 
For a finite set $\K$, a vector $v\in\N^{\K}$ has the components $v_t$, 
$t\in\K$; we write $|v|=\sum_{t\in \K} v_t$, and $e_t$ is the unit vector 
for~$t$. The zero vector is denoted by $0$. 
A multiset over an alphabet $O$ is written as a string; $\lambda$ is 
the empty multiset. For objects $a_t$, $t\in\K$, let $a^v$ be the multiset 
which contains $v_t$ copies of each $a_t$.

For basic notions and results in formal language theory we refer to 
handbooks like~\cite{RozenbergSalomaa1997}.


\subsection{Simple purely catalytic P systems}\label{sec:pcat2}

The main model from the area of membrane computing we consider in 
this paper is that of P systems with only one membrane region, using only 
catalytic rules and two catalysts:

\begin{definition}
A \emph{simple purely catalytic P system} with two catalysts, 
$d$ inputs and $k$ outputs is a construct
\[
\Pi=(O,\{c_1,c_2\},(i_1,\dots,i_d),(t_1,\dots,t_k),w,R),
\]
where $O$ is the alphabet of objects, $c_1,c_2\in O$ are the catalysts, 
$i_1,\dots,i_d$ are distinct input objects, $t_1,\dots,t_k$ are distinct 
terminal objects, $w$ is a multiset which contains each catalyst exactly 
once, and $R$ is a finite set of rules $c_iX\to c_iu$ with $i\in\{1,2\}$, 
$X\in O\setminus\{c_1,c_2\}$ and $u\in(O\setminus\{c_1,c_2\})^*$. 
Input objects, terminal objects and catalysts are pairwise different.
\end{definition}

On input $m=(m_1,\dots,m_d)$, the initial configuration is 
$w\,i_1^{m_1}\cdots i_d^{m_d}$. In each step a non-extendable applicable 
multiset of rules is applied (\emph{maximally parallel derivation mode}). 
For two catalysts this means: each catalyst takes part in at most one rule 
per step, and if a catalyst takes part in no rule, then it cannot process any 
of the objects which are not consumed in this step. Such a catalyst is 
called \emph{idle} in this step. A configuration is \emph{halting} if no rule 
is applicable. The \emph{result} of a halting computation is the vector of 
the numbers of $t_1,\dots,t_k$ in its last configuration.

We write $c_i:X\to u$ for the rule $c_iX\to c_iu$, and 
$c_i:X_1\to X_2\to\dots\to X_n$ for the rules $c_i:X_j\to X_{j+1}$, 
$1\le j<n$.


\subsection{Register machines}\label{sec:regmach}

A \emph{register machine} has registers $1,\dots,\mu$, a finite set of 
labels $B$ with an initial label $\ell_0$ and a final label $\ell_h$, and 
for each label exactly one instruction of the following forms.
\begin{itemize}[nosep]
\item $\ell:(\ADD(r),q,s)$: increment register $r$ and continue with $q$ 
	or with $s$.
	
\item $\ell:(\SUB(r),q,s)$: if register $r$ is not empty, decrement it and 
	continue with $q$; otherwise continue with $s$.
\item $\ell_h:\mathrm{HALT}$: stop the computation.
\end{itemize}

If the two successor labels of an $\ADD$-instruction coincide, we write
$\ell:(\ADD(r),q)$ for $\ell:(\ADD(r),q,q)$. For a machine with $k$
outputs, the last $k$ registers are the output registers. We denote the
$j$-th of these by $O_j=\mu-k+j$. Each $O_j$ is initially empty and
appears only in $\ADD$-instructions. We write $\OUT(j)$ for $\ADD(O_j)$,
with the same successor label or labels. Each execution increases $O_j$
by one, represented in the simulation by one copy of $t_j$.

A register machine is called \emph{deterministic} if $q=s$ in every 
$\ADD$-instruction. 

An input $m\in\N^d$ is stored in the first $d$ working registers.
All other registers are initially empty. The result of a halting computation
is the vector of final contents of $O_1,\dots,O_k$.

For the following propositions we refer to \cite{minsky,overview}.

\begin{proposition}\label{lem:rel}
For every recursively enumerable $S\subseteq\N^d\times\N^k$ 
there is a register machine with $d+k+2$ registers such that for 
every input $m\in\N^d$ the results of its halting computations 
are exactly the vectors $n$ with $(m,n)\in S$.
\end{proposition}

\begin{proposition}\label{prop:accept}
For every $d\ge 0$ and every recursively enumerable set 
$L\subseteq\N^{d}$ there is a deterministic register machine 
with $d+2$ registers and without output which halts on input 
$m\in\N^{d}$ if and only if $m\in L$.
\end{proposition}

\begin{proposition}\label{prop:gen}
For every $k\ge0$ and every recursively enumerable set 
$L\subseteq\N^{k}$ there is a non-deterministic register machine 
with $k+2$ registers and without input which has a halting computation 
with output $m\in\N^{k}$ if and only if $m\in L$.
\end{proposition}


\section{Sweep Machines}\label{sec:sweep}


A P system with two catalysts cannot access a single register directly. 
What we will be able to do is the following: go through \emph{all} stored 
objects once, in an order chosen in a non-deterministic way, recognize 
the kind of each object, control this process by a finite automaton, and 
add objects. This leads to the following model.

\begin{definition}
A \emph{sweep machine} with $d$ inputs and $k$ outputs is a construct 
\[
\Sw=(\K,B,\ell_0,\ell_h,g_0,(\kappa_1,\dots,\kappa_d),
(\Au_\ell)_{\ell\in B\setminus\{\ell_h\}})
\] 
where $\K$ is a finite set of \emph{kinds}, $B$ is a finite set of labels 
with $\ell_0,\ell_h\in B$, $g_0\in\N^{\K}$ with $g_0\ne0$, and 
$\kappa_1,\dots,\kappa_d\in\K$ are distinct input kinds. 
Each $\Au_\ell=(Z_\ell,I_\ell,\Delta_\ell,E_\ell)$ consists of
\begin{itemize}[nosep]
\item a finite set $Z_\ell$ of states; these sets are pairwise disjoint,
\item a finite set $I_\ell\subseteq Z_\ell\times\N^{\K}\times\N^k$ of \emph{starts} $(z,g,\tau)$,
\item a finite set $\Delta_\ell\subseteq Z_\ell\times\K\times\N^{\K}
\times Z_\ell$ of \emph{transitions} $(z,t,g,z')$,
\item a set $E_\ell\subseteq Z_\ell\times B$ of \emph{exits}.
\end{itemize}

A configuration is a triple $(\ell,v,o)$ with $\ell\in B$, $v\in\N^{\K}$ 
and $o\in\N^k$. For $\ell\ne\ell_h$, a \emph{sweep} leads from 
$(\ell,v,o)$ to $(\ell',v',o')$ if there are a start $(z_0,g,\tau)\in I_\ell$, 
transitions $(z_{i-1},t_i,g_i,z_i)\in\Delta_\ell$ for $1\le i\le|v|$, and 
an exit $(z_{|v|},\ell')\in E_\ell$ such that
\[
\sum_{i=1}^{|v|}e_{t_i}=v,\qquad 
v'=v+g+\sum_{i=1}^{|v|}g_i,\qquad o'=o+\tau .
\]

On input $m\in\N^d$, the initial configuration is 
$\bigl(\ell_0,\ g_0+\sum_{i}m_ie_{\kappa_i},\ 0\bigr)$. 
If a configuration $(\ell_h,v,o)$ is reached, the machine halts with 
the result $o$.
\end{definition}

So a transition $(z,t,g,z')$ reads one object of the kind $t$ and 
adds the objects given by $g$. Each object present at the 
beginning of the sweep is read exactly once, and the added 
objects are read only in the next sweep. No objects are ever 
removed. As $g_0\neq0$, there is always at least one object.

\paragraph{Sweep machines as simple P systems.} 
A sweep machine can be written as a simple P system with 
cooperative rules, working in the sequential derivation mode. 
Let $a_t$ stand for an object of the kind $t$ which has not been 
read yet, and $b_t$ for one which has already been read or has
 just been added. Then a start, a transition and an exit correspond 
 to the rules
\[
\ell\to z\,b^{g}\,t_1^{\tau_1}\cdots t_k^{\tau_k},\qquad 
z\,a_t\to z'\,b_t\,b^{g},\qquad z\to\ell' ,
\]
where the last rule may be applied only if no object $a_t$ is 
present; in the next sweep, the objects $a_t$ and $b_t$ exchange 
their roles. If nothing is added or produced, then one sweep is just 
a computation of a finite multiset automaton \cite{CMM}, which is 
practically the same as an accepting simple P system. So the 
task of the following sections is to replace the cooperative rules 
$z\,a_t\to z'\,b_t\,b^g$ and the check for the absence of objects by 
purely catalytic rules.

\begin{example}\label{ex:double}
The function $f(m)=2^m$ is computed as follows. 
The kinds are $x$ (input), $\bar x$ (counts the doublings), 
$y$ (value) and $\bar y$ (counts the output). At the beginning, 
there are~$m$ objects~$x$ and one object~$y$. In a sweep, 
objects~$x$ and~$\bar x$ can be read in pairs, so a finite 
automaton can check whether there are more objects~$x$ 
than $\bar x$ or equally many.

\begin{itemize}[nosep]
\item Label $\ell_0$: If there are more objects $x$ than $\bar x$, 
then one $\bar x$ is added, and each time an object $y$ is read, 
another $y$ is added. This doubles the number of objects $y$. 
The next label is $\ell_0$ again. If there are as many objects $x$ 
as $\bar x$, then nothing is added, and the next label is $\ell_1$.

\item Label $\ell_1$: If there are more objects $y$ than $\bar y$, 
then one $\bar y$ is added and one $t_1$ is produced, and the 
next label is $\ell_1$ again. If there are as many objects $y$ as 
$\bar y$, then the next label is $\ell_h$.
\end{itemize}

After $m$ doublings there are $2^m$ objects $y$, and the second 
phase produces $2^m$ copies of $t_1$. For the comparisons, use 
the two $\SUB$-automata in the proof of Proposition~\ref{prop:sweep}, 
first for $(x,\bar x)$ and then for $(y,\bar y)$. On the positive branch
at $\ell_0$, every transition reading $y$ has the form $(z,y,e_y,z')$: 
it adds one new $y$ for each old $y$ read. On the positive branch at 
$\ell_1$, the start also produces one $t_1$.
\end{example}

\begin{proposition}\label{prop:sweep}
For every register machine $M$ there is a sweep machine $\Sw$ 
which has the same results as $M$ for every input. Each instruction 
of $M$ is simulated by one sweep, and each sweep adds at most 
one object.
\end{proposition}

\begin{proof}
Let $M$ have $\mu$ registers, of which the last $k$ are output registers.
We take $\K=\{0\}\cup\{r^+,r^-\mid 1\le r\le\mu-k\}$, $g_0=e_0$
and $\kappa_i=i^+$. The kind $0$ ensures that $g_0\ne0$.
Working register $r$ has contents $v_{r^+}-v_{r^-}$, and output
register $O_j$ has contents $o_j$. These equalities hold initially.
The sweep machine has the same labels as $M$. In the following list, 
$t$ stands for an arbitrary kind, and $u$ for an arbitrary kind different 
from $r^+$ and $r^-$. The transitions add nothing, i.e., $g=0$, and 
are written as $z\xrightarrow{t}z'$.
\begin{itemize}
\item $\ell:(\ADD(r),q,s)$ for a working register $r$: one state $z$, 
the start $(z,e_{r^+},0)$,
the transitions $z\xrightarrow{t}z$, and the exits $(z,q)$, $(z,s)$. 
All objects are read, and one object of the kind $r^+$ is added.

\item $\ell:(\OUT(j),q,s)$, that is, $\ell:(\ADD(O_j),q,s)$:
one state $z$, the start $(z,0,e_j)$, the transitions $z\xrightarrow{t}z$,
and the exits $(z,q)$ and $(z,s)$. When $q=s$ there is a single exit.

\item $\ell:(\SUB(r),q,s)$: there are two starts, one for each guess.

\emph{Register $r$ is empty.} Start $(z,0,0)$, transitions 
$z\xrightarrow{u}z$, $z\xrightarrow{r^+}\hat z$, 
$\hat z\xrightarrow{r^-}z$, and the exit $(z,s)$. 
The objects of the kinds $r^+$ and $r^-$ are read in pairs. 
As all objects have to be read, the sweep is possible if and only if 
$v_{r^+}=v_{r^-}$.

\emph{Register $r$ is not empty.} Start $(p,e_{r^-},0)$, transitions 
$p\xrightarrow{u}p$, $p\xrightarrow{r^+}\hat p$, 
$\hat p\xrightarrow{r^-}p$, $p\xrightarrow{r^+}p'$, 
$p'\xrightarrow{u}p'$, $p'\xrightarrow{r^+}p'$, and the exit $(p',q)$. 
In addition to the pairs, at least one object of the kind $r^+$ is read. 
So the sweep is possible if and only if $v_{r^+}>v_{r^-}$. One object 
of the kind $r^-$ is added, which decreases the difference by one.
\end{itemize}
In each case the possible sweeps correspond exactly to the steps 
of $M$.
\end{proof}


Theorem~\ref{thm:main} now follows from Propositions~\ref{lem:rel}
and~\ref{prop:sweep} and the following result, proved in the next two 
sections.

\begin{theorem}\label{thm:sweep}
For every sweep machine $\Sw$ there is a simple purely catalytic 
P system $\Pi$ with two catalysts such that for every input $m$ 
the results of the halting computations of $\Pi$ on $m$ in the 
maximally parallel derivation mode are exactly the results of 
$\Sw$ on $m$.
\end{theorem}


\section{The P System for a Sweep Machine}\label{sec:system}


Let $\Sw$ be a sweep machine. For each nonhalting label $\ell$ with
$I_\ell=\varnothing$, introduce a fresh state $z$ with no exit and
take $(z,0,0)$ as its sole start. Then, for every state $z$ having
neither an outgoing transition nor an exit, add the loops $(z,t,0,z)$
for all $t\in\K$. This includes the fresh states just introduced.
A sweep that enters any of these states can never take an exit.
Thus the completed sweeps on every input are exactly the original ones.
We may now assume that every nonhalting label has a start and that
each state has an outgoing transition or an exit.

An object of the kind $t$ is represented
by a \emph{unit} of the kind $t$. A unit at rest has the form $a_t$, which 
only $c_1$ can process, or the form $b_t$, which only $c_2$ can process. 
For one sweep, all units are converted from $a_t$ into $b_t$ 
(\emph{pass phase}) and then back from $b_t$ into $a_t$ 
(\emph{return phase}). A single \emph{control object} determines the 
phases.


\subsection{Words}\label{sec:words}

We describe the order in which a conversion needs the two catalysts by a 
word over $\{1,2\}$: the letter $i$ stands for a step of the catalyst $c_i$. 
The \emph{height} of a word $w$ is
\[
\eta(w)=2\,|w|_1-5\,|w|_2 ,
\]
where $|w|_i$ is the number of letters $i$ in $w$. Each conversion 
$a_t\Rightarrow b_t$ gets a word $\omega_t$. All conversions 
$b_t\Rightarrow a_t$ use the same word $\rho=2\,1^{10}\,2^3$ with 
$\eta(\rho)=0$. The words $\omega_t$, $t\in\K$, have to satisfy the 
following conditions.

\begin{enumerate}[label=(W\arabic*),nosep]
\item They are pairwise different, but have the same length $\Lambda$.
\item $\eta(\omega_t)=0$, and every non-empty proper prefix of 
$\omega_t$ has a height between $1$ and $10$.

\item $\omega_t$ begins with $1112$, it ends with $22$, and $22$ 
occurs nowhere else in $\omega_t$.
\end{enumerate}

\begin{lemma}\label{lem:words}
For every finite set $\K$ there are words $\omega_t$, $t\in\K$, with 
the properties (W1)--(W3).
\end{lemma}
\begin{proof}
Let $2^s\ge|\K|$. We take the words
\[
1112\ 1112\ \ X_1X_2\cdots X_s\ \ 1111\ 22\qquad\text{with } 
X_i\in\{1112112,\ 1121112\}.
\]
There are $2^s$ of them, all of length $\Lambda=7(s+2)$. 
The prefix $1112\,1112$ passes the heights $2,4,6,1,3,5,7,2$. 
Starting from height $2$, the two words for $X_i$ pass the heights 
$4,6,8,3,5,7,2$ and $4,6,1,3,5,7,2$, so the height is $2$ again. 
The last part passes the heights $4,6,8,10,5,0$. (W3) is obvious.
\end{proof}

\begin{figure}[ht]\centering
\begin{tikzpicture}[x=.62cm,y=.155cm,font=\footnotesize]
\draw[gray!35] (0,-5) grid[xstep=1,ystep=5] (14,15);
\draw[-Latex] (0,0)--(14.8,0) node[right]{step};
\draw[-Latex] (0,-6)--(0,17.5) node[above]{height};
\foreach \y in {-5,5,10,15} \node[left] at (0,\y){$\y$};
\foreach \x in {2,4,...,14} \node[below,gray] at (\x,-5.2){$\x$};
\draw[accent,very thick] plot coordinates 
{(0,0)(1,-5)(2,-3)(3,-1)(4,1)(5,3)(6,5)(7,7)(8,9)(9,11)
	(10,13)(11,15)(12,10)(13,5)(14,0)};
\draw[navy,very thick] plot coordinates {(0,0)(1,2)(2,4)(3,6)
	(4,1)(5,3)(6,5)(7,7)(8,2)(9,4)(10,6)(11,8)(12,10)(13,5)(14,0)};
\draw[green,very thick,densely dashed] plot coordinates 
	{(0,0)(1,2)(2,4)(3,6)(4,1)(5,3)(6,5)(7,7)(8,9)(9,4)
	(10,6)(11,8)(12,10)(13,5)(14,0)};
\draw[accent,very thick] (15.6,13)--(16.5,13) node[right,black]
	{$\rho$ \ (all $b_t\Rightarrow a_t$)};
\draw[navy,very thick] (15.6,9.5)--(16.5,9.5) node[right,black]
	{$\omega_x$ \ ($a_x\Rightarrow b_x$)};
\draw[green,very thick,densely dashed] (15.6,6)--(16.5,6) 
	node[right,black]{$\omega_y$ \ ($a_y\Rightarrow b_y$)};
\end{tikzpicture}
\caption{Heights of the prefixes. A step of $c_1$ counts $+2$, 
a step of $c_2$ counts $-5$. The words $\omega_x$ and 
$\omega_y$ differ only in the steps 8 and 9.}\label{fig:heights}
\end{figure}
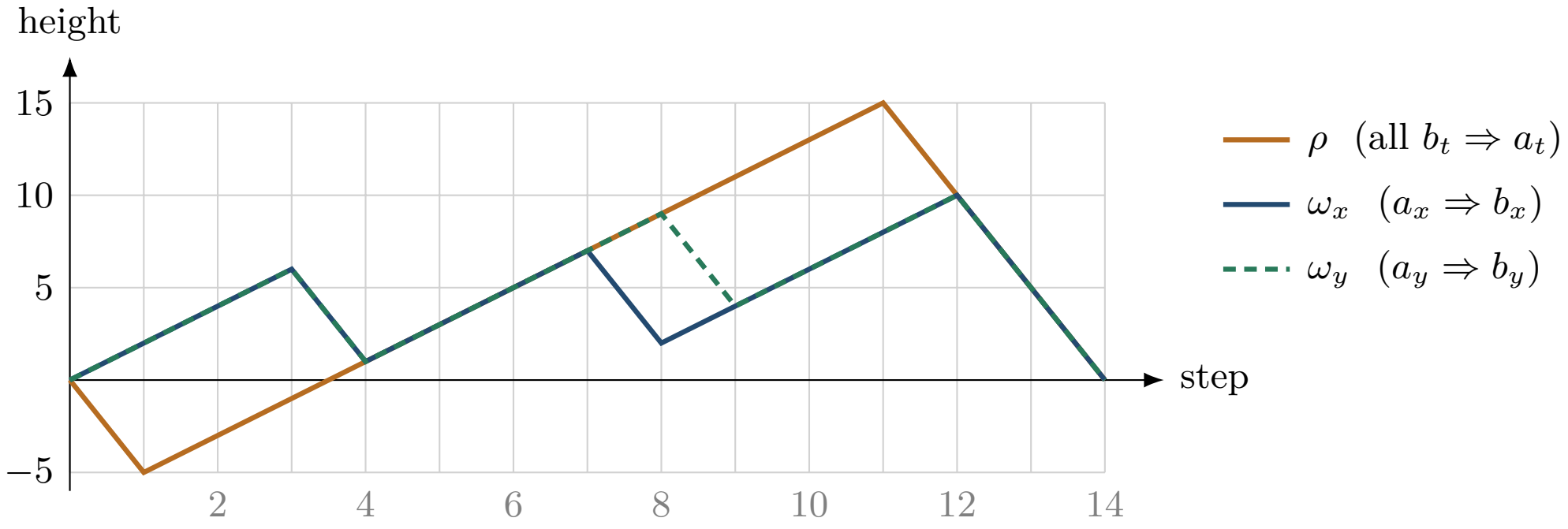

For two kinds $x$ and $y$ there are shorter words, for example
\begin{equation}\label{eq:two}
\omega_x=1112\ 1112\ 1111\ 22,\qquad 
\omega_y=1112\ 11112\ 111\ 22 .
\end{equation}
Figure~\ref{fig:heights} shows the heights of their prefixes and 
of the prefixes of $\rho$. The words $\omega_t$ never go below 
zero, and they stay clearly below the maximum $15$ of $\rho$. 
This will be used to show that no conversion $b_t\Rightarrow a_t$ 
takes place in a pass phase.

\subsection{Units}

For each kind $t$ let $A_{t,1}=a_t$, $A_{t,\Lambda+1}=b_t$, 
$B_{t,1}=b_t$ and $B_{t,15}=a_t$. For a word $w$, let $w(j)$ be its 
$j$-th letter. The rules for units are the following.
\begin{align*}
\text{Conversion }a_t\Rightarrow b_t:\quad & 
	c_i:A_{t,j}\to A_{t,j+1}\quad\text{for }1\le j\le\Lambda,\ 
	i=\omega_t(j);\\
\text{Conversion }b_t\Rightarrow a_t:\quad & 
	c_i:B_{t,j}\to B_{t,j+1}\quad\text{for }1\le j\le14,\ i=\rho(j);\\
\text{Deletion}:\quad & c_1:a_t\to K^{10},\qquad c_1:K\to\lam .
\end{align*}
A deletion takes eleven steps of $c_1$. The objects $A_{t,j}$ with 
$2\le j\le\Lambda$ and $B_{t,j}$ with $2\le j\le14$ are called 
\emph{unfinished units}. A \emph{unit} is a unit at rest or an unfinished 
unit; the objects $K$ are not units.


\subsection{Control Object}

\emph{Pass phase.} For each state $z\in Z_\ell$ of each automaton 
there is a control object $P_z$. For each transition $\delta=(z,t,g,z')$ 
there is a \emph{round}: the control object goes from $P_z$ to 
$P_{z'}$ in $\Lambda$ steps, and in each step it is processed by the 
catalyst which is \emph{not} needed by the word $\omega_t$. 
Let $D_{\delta,1}=P_z$, and let $D_{\delta,2},\dots,D_{\delta,\Lambda}$ 
be new objects. The rules are
\begin{align*}
& c_{3-i}:D_{\delta,j}\to D_{\delta,j+1}\quad
	\text{for }1\le j<\Lambda,\ i=\omega_t(j);\qquad 
	c_1:D_{\delta,\Lambda}\to P_{z'}\,b^{g};\\
& \text{exit: }c_2:P_z\to R^{\ell'}\quad\text{for every }(z,\ell')\in E_\ell .
\end{align*}

\emph{Return phase} and start of the next sweep. For each label 
$\ell\in B$ there are the rules
\begin{align*}
& c_1:R^\ell\to S^\ell_1,\qquad 
	c_2:S^\ell_1\to\dots\to S^\ell_{10}\to T^\ell_1,\qquad 
	c_1:T^\ell_1\to T^\ell_2\to T^\ell_3\to R^\ell;\\
& \text{exit, for }\ell\ne\ell_h:\quad c_1:R^\ell\to U^\ell,\qquad 
	c_1:U^\ell\to P_z\,b^{g}\,t_1^{\tau_1}\cdots t_k^{\tau_k}\quad
	\text{for every start }(z,g,\tau)\in I_\ell .
\end{align*}
\emph{End phase.} All units are deleted, and finally the control object 
is erased.
\begin{align*}
& c_1:R^{\ell_h}\to V_1,\qquad c_1:V_1\to\dots\to V_5\to W_1,\qquad 
	c_2:W_1\to\dots\to W_{11}\to V_1,\qquad c_1:V_1\to\lam .
\end{align*}

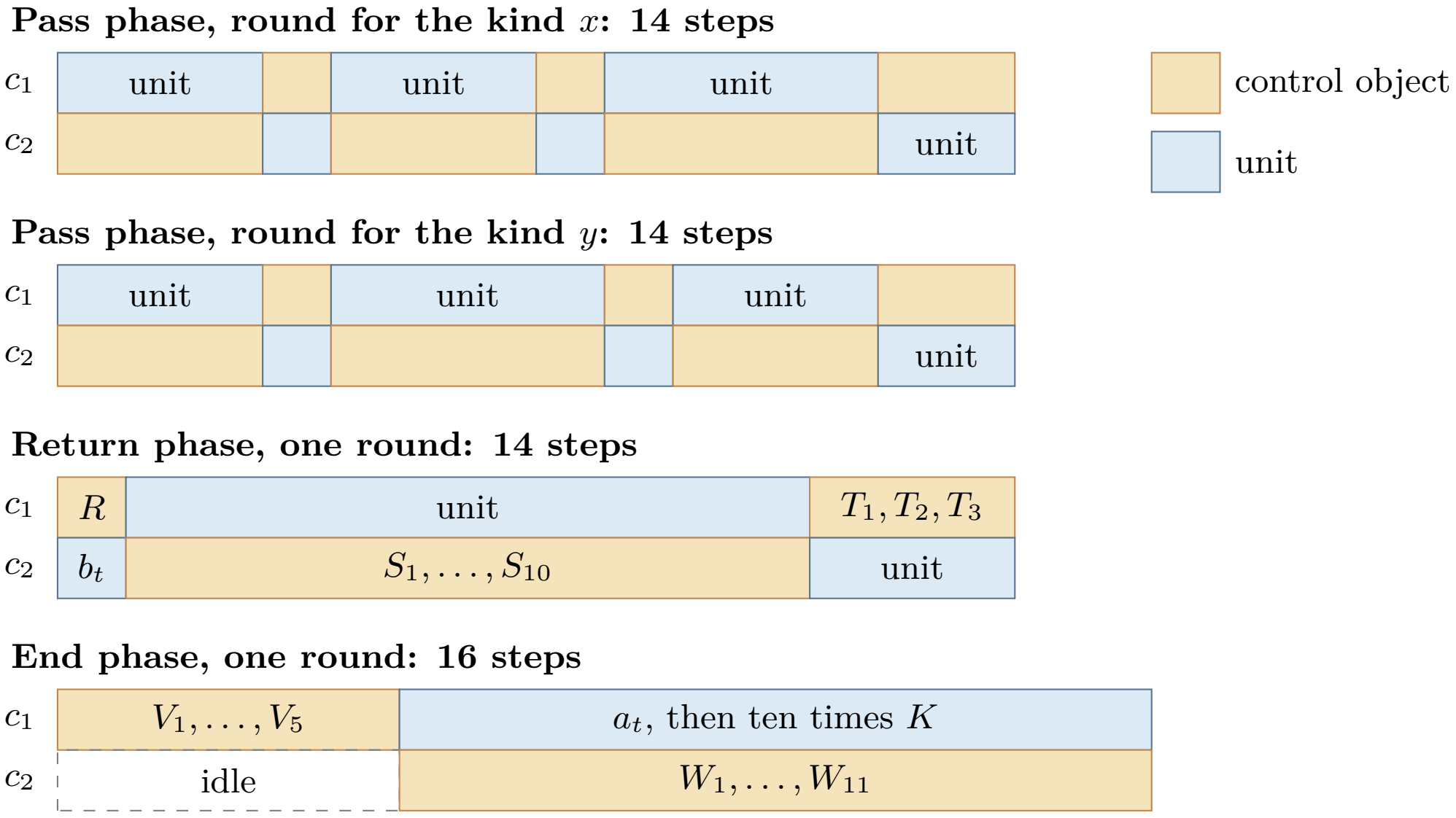
\begin{figure}[ht]\centering
\begin{tikzpicture}[x=.62cm,y=.55cm,font=\footnotesize]
\tikzset{job/.style={draw=navy!75,fill=unitblue},
	ctrl/.style={draw=accent!80,fill=controlgold},
	idl/.style={draw=gray,dashed}}
\newcommand{\row}[2]{\node[left] at (-.1,#1+.5){$c_#2$};}
\newcommand{\bl}[5]{\draw[#1] (#2,#4) rectangle (#3,#4+1) 
	node[pos=.5]{#5};}
\node[anchor=west,font=\footnotesize\bfseries] at (-.9,11.5)
	{Pass phase, round for the kind $x$: 14 steps};
\row{10}{1}\row{9}{2}
\bl{job}{0}{3}{10}{unit}\bl{ctrl}{3}{4}{10}{}\bl{job}{4}{7}{10}{unit}\bl{ctrl}
	{7}{8}{10}{}\bl{job}{8}{12}{10}{unit}\bl{ctrl}{12}{14}{10}{}
\bl{ctrl}{0}{3}{9}{}\bl{job}{3}{4}{9}{}\bl{ctrl}{4}{7}{9}{}\bl{job}{7}{8}{9}{}
	\bl{ctrl}{8}{12}{9}{}\bl{job}{12}{14}{9}{unit}
\node[anchor=west,font=\footnotesize\bfseries] at (-.9,8)
	{Pass phase, round for the kind $y$: 14 steps};
\row{6.5}{1}\row{5.5}{2}
\bl{job}{0}{3}{6.5}{unit}\bl{ctrl}{3}{4}{6.5}{}\bl{job}{4}{8}{6.5}{unit}
	\bl{ctrl}{8}{9}{6.5}{}\bl{job}{9}{12}{6.5}{unit}\bl{ctrl}{12}{14}{6.5}{}
\bl{ctrl}{0}{3}{5.5}{}\bl{job}{3}{4}{5.5}{}\bl{ctrl}{4}{8}{5.5}{}
	\bl{job}{8}{9}{5.5}{}\bl{ctrl}{9}{12}{5.5}{}\bl{job}{12}{14}{5.5}{unit}
\node[anchor=west,font=\footnotesize\bfseries] at (-.9,4.5)
	{Return phase, one round: 14 steps};
\row{3}{1}\row{2}{2}
\bl{ctrl}{0}{1}{3}{$R$}\bl{job}{1}{11}{3}{unit}\bl{ctrl}{11}{14}{3}
	{$T_1,T_2,T_3$}
\bl{job}{0}{1}{2}{$b_t$}\bl{ctrl}{1}{11}{2}{$S_1,\dots,S_{10}$}
	\bl{job}{11}{14}{2}{unit}
\node[anchor=west,font=\footnotesize\bfseries] at (-.9,1)
	{End phase, one round: 16 steps};
\row{-.5}{1}\row{-1.5}{2}
\bl{ctrl}{0}{5}{-.5}{$V_1,\dots,V_5$}\bl{job}{5}{16}{-.5}
	{$a_t$, then ten times $K$}
\bl{idl}{0}{5}{-1.5}{idle}\bl{ctrl}{5}{16}{-1.5}{$W_1,\dots,W_{11}$}
\bl{ctrl}{16}{17}{10}{}\node[right] at (17,10.5){control object};
\bl{job}{16}{17}{8.7}{}\node[right] at (17,9.2){unit};
\end{tikzpicture}
\caption{The intended schedule for the words (\ref{eq:two}). 
In the pass phase and in the return phase, each step is used by 
exactly one unit and the control object.}\label{fig:schedule}
\end{figure}


\subsection{Traps and Initial Configuration}

Every object introduced so far, except for $a_t$, $b_t$ and the terminal 
objects, has rules for exactly one catalyst, its \emph{proper} catalyst. 
Accordingly, we speak of \emph{$c_1$-objects} and \emph{$c_2$-objects}. 
Every $P_z$ has a rule for $c_2$: the state $z$ has a transition or an
exit, and every $\omega_t$ starts with $1$. Each $U^\ell$ has a rule
for $c_1$ because $I_\ell$ contains a start. For each object $X$
with a proper catalyst, including $K$ but excluding $a_t$ and $b_t$,
we add the \emph{trap rule} $c:X\to\trap$, where $c$ is the other catalyst. 
Moreover, we add $c_1:\trap\to\trap$ and $c_2:\trap\to\trap$. 
The objects $a_t$ and $b_t$ have no trap rules.

The initial configuration without input is $c_1\,c_2\,R^{\ell_0}\,a^{g_0}$. 
The input object $i_j$ is $a_{\kappa_j}$ for $1\le j\le d$. So on input 
$m$, the computation starts with $R^{\ell_0}$ and the units $a^v$, 
where $v=g_0+\sum_jm_je_{\kappa_j}$.


\section{Correctness}\label{sec:proof}


A computation in which $\trap$ occurs never halts. We therefore only 
consider \emph{trap-free} computations, in which no trap rule is applied.

A configuration is \emph{clean} if, besides the catalysts and terminal 
objects, it consists of one control object $X$ and units at rest only. 
We write $\clean{X}{\alpha}{\beta}$ if the units are $a^\alpha b^\beta$ 
with $\alpha,\beta\in\N^{\K}$. There is always exactly one control object 
until it is erased.


\subsection{Idle Catalysts and Halting}

\begin{lemma}\label{lem:idle}
Let $C$ be a configuration with the control object $X$, and consider a 
trap-free step from $C$.
\begin{enumerate}[label=(\alph*),nosep]
\item If $c_1$ is idle, then $C=\clean{X}{0}{\beta}$ for some $\beta$, 
$X$ is a $c_2$-object, and $c_2$ processes $X$.
\item If $c_2$ is idle, then $C=\clean{X}{\alpha}{0}$ for some $\alpha$, 
$X$ is a $c_1$-object, and $c_1$ processes $X$.
\end{enumerate}
In both cases the next configuration is clean, unless the control object is 
erased. Conversely, if $C=\clean{X}{0}{\beta}$ and $X$ is a $c_2$-object, 
then $c_1$ is idle; if $C=\clean{X}{\alpha}{0}$ and $X$ is a $c_1$-object, 
then $c_2$ is idle.
\end{lemma}

\begin{proof}
(a) Except for the objects $b_t$, the terminal objects and the catalysts, 
every object can be processed by $c_1$, possibly by a trap rule. 
As $c_1$ is idle, all these objects are consumed by $c_2$, so there is 
at most one of them. The control object is one of them. Hence, 
$C=\clean{X}{0}{\beta}$, and $c_2$ processes $X$ by a proper rule. 
(b) is symmetric. A rule for a control object yields one control object, 
units at rest and terminal objects, or erases the control object.

Conversely, for $C=\clean{X}{0}{\beta}$ with a $c_2$-object $X$, the 
only rule applicable for $c_1$ is the trap rule for $X$. As the step is 
trap-free, $c_1$ is idle. The other case is symmetric.
\end{proof}

\begin{lemma}\label{lem:erase}
In every halting computation the control object is erased, and this 
happens in the configuration $\clean{V_1}{0}{0}$. The computation 
halts immediately afterwards.
\end{lemma}
\begin{proof}
Every control object can be processed, so it must be erased, which 
is only possible by $c_1:V_1\to\lam$. Assume that there is a unit when 
this rule is applied. In this step no unit is deleted, because only $c_1$ 
can begin a deletion. Every unit can be processed, and conversions do 
not change the number of units; so all units have to be deleted later. 
After the step in which the last deletion begins, there are neither units 
nor a control object, but at least ten objects $K$. In the next step $c_1$ 
processes at most one of them, and $c_2$, which can process nothing 
but objects $K$, has to apply $K\to\trap$, a contradiction. If there is no 
unit, but an object $K$ when $V_1\to\lam$ is applied, then $c_2$ has to 
apply $K\to\trap$ in this step, again a contradiction.
\end{proof}

So a halting computation passes through clean configurations until it 
reaches $\clean{V_1}{0}{0}$. We now investigate how one clean 
configuration can follow another.


\subsection{The Geometry Behind the Proof}\label{sec:geometry}

Before we continue with the formal proof, we visualize its idea with pictures. 

\begin{figure}[ht]\centering
\begin{tikzpicture}[font=\footnotesize,>=Latex]
\begin{scope}[x=.5cm,y=.5cm]
\draw[gray!30] (0,0) grid (11,11);
\draw[->] (0,0)--(11.6,0) node[below]{$c_1$};
\draw[->] (0,0)--(0,11.6) node[left]{$c_2$};
\foreach \i in {2,4,...,10}{\node[below,gray] at (\i,0){$\i$};
	\node[left,gray] at (0,\i){$\i$};}
\draw[gray,dashed] (0,0)--(11,11);
\draw[navy,very thick] (0,0)--(3,0)--(3,1)--(6,1)--(6,2)--(10,2)--(10,4);
\draw[accent,very thick] (0,0)--(0,3)--(1,3)--(1,6)--(2,6)--(2,10)--(4,10);
\draw[gray!80,densely dotted,thick] (6,2)--(2,6);
\fill[navy] (6,2) circle(2.6pt);\fill[accent] (2,6) circle(2.6pt);
\fill[black] (4,4) circle(2pt);
\node[navy,anchor=north west] at (6.1,1.95){unit};
\node[accent,anchor=south east,fill=white,
	inner sep=1pt] at (1.75,6.35){};
\node[accent,anchor=west,fill=white,inner sep=1.5pt] at (2.3,8.6)
	{control object};
\node[anchor=west,fill=white,inner sep=1pt] at (4.25,3.95){$(4,4)$};
\end{scope}
\begin{scope}[shift={(7.6,1.1)},x=.62cm,y=.62cm]
\fill[unitblue] (0,0)--(5,0)--(11,2.4)--(11,4.4)--cycle;
\draw[gray!30] (0,0) grid (11,5);
\draw[->] (0,0)--(11.6,0) node[below]{$c_1$};
\draw[->] (0,0)--(0,5.6) node[left]{$c_2$};
\foreach \i in {2,4,...,10}\node[below,gray] at (\i,0){$\i$};
\foreach \i in {1,...,4}\node[left,gray] at (0,\i){$\i$};
\draw[gray,dashed] (0,0)--(11,4.4);
\draw[accent,very thick] (0,0)--(0,1)--(10,1)--(10,4);
\draw[navy,very thick] (0,0)--(3,0)--(3,1.06)--(6,1.06)--(6,2)--
	(10,2)--(9.94,4);
\draw[green,very thick,densely dashed] (0,-.07)--(3.07,-.07)--
	(3.07,.94)--(7,.94)--(7,1.93)--(10.07,1.93)--(10.07,4);
\fill (10,4) circle(2.4pt);\node[anchor=south] at (10,4.05){$(10,4)$};
\node[navy] at (5.45,1.6){$\omega_x$};\node[green] at (7.5,1.45)
	{$\omega_y$};\node[accent] at (.55,1.35){$\rho$};
\node[gray!60!black,rotate=21.8] at (5.2,2.45){$2x=5y$};
\end{scope}
\end{tikzpicture}
\caption{Left: a round for the kind $x$. The control object walks the 
mirror image of the route $\omega_x$ of the unit. After $8$ steps, 
the unit is at $(6,2)$ and the control object at $(2,6)$; the sum is 
$(8,8)$, so the midpoint lies on the diagonal. Right: three routes to 
the same point. The routes of the pass phase stay in the shaded 
strip, but the route $\rho$ leaves it.}\label{fig:routes}
\end{figure}
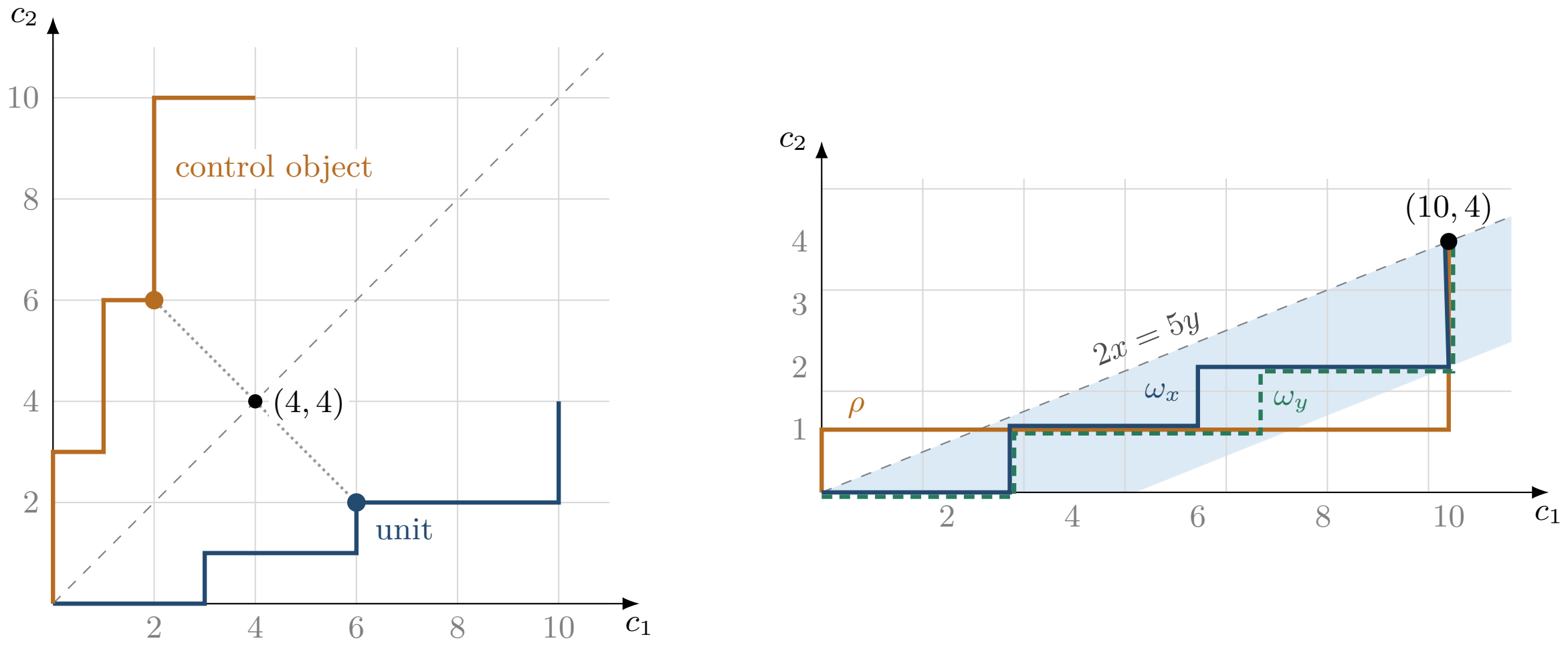

\paragraph{Kinds are routes.} We consider a step of $c_1$ as a step to 
the right in the plane and a step of $c_2$ as a step upwards. Then a 
word over $\{1,2\}$ describes a route starting in $(0,0)$. The words 
$\omega_x$, $\omega_y$ of (\ref{eq:two}) and the word $\rho$ describe 
three different routes to the same point $(10,4)$, see the right part of 
Figure~\ref{fig:routes}. This point lies on the line $2x=5y$, and the height 
$\eta$ of a word is the value $2x-5y$ for the point reached, so it 
measures the distance from this line. 

Condition (W2) says that the routes for the pass phase stay inside the 
strip $0\le 2x-5y\le10$. The route $\rho$ for the way back leaves this 
strip on both sides, as it passes points of height $-5$ and $15$. For more 
than two kinds we need more routes. By Lemma~\ref{lem:words}, all of 
them end in the same point $(5(s+2),2(s+2))$, which lies on the same line.

\paragraph{The control object walks the mirror image.} If both catalysts 
work in each step, then after $n$ steps each of them has made exactly 
$n$~steps, so the total work is $(n,n)$. In a round for the kind $t$, the 
control object walks the route $\omega_t$ reflected at the diagonal, see 
the left part of Figure~\ref{fig:routes}. Hence the units have to walk 
exactly the route $\omega_t$ in this round, and a single unit can do this 
only if it is of the kind $t$.

\paragraph{Irregularities cannot compensate each other.} 
Consider a part of a computation from one clean configuration to the 
next one in which both catalysts work in each of its $n$ steps. 
Let $k_1$ and $k_2$ be the numbers of steps of the control object 
with $c_1$ and $c_2$, let $e$ be the number of steps in which the 
control object does not move, and let $d$ be the number of deletions. 
Then $n=k_1+k_2+e$. Each conversion contributes a multiple of 
$(5,2)$ to the work, and each deletion contributes $(11,0)$. 
As the total work is $(n,n)$, we obtain
\[
(k_1,k_2)+e\,(1,1)=j\,(2,5)+d\,(0,11)\qquad\text{for some }j\in\N .
\]
Now let $L(x,y)=2y-5x$. As $L(2,5)=0$, $L(1,1)=-3$ and $L(0,11)=22$, 
this yields
\begin{equation}\label{eq:geo}
L(k_1,k_2)=3e+22d .
\end{equation}
Conversions are invisible for $L$, whereas each irregularity, i.e., a 
step without the control object or a deletion, moves the control object 
away from the line $5x=2y$, and always to the same side. Therefore 
irregularities cannot compensate each other.

\paragraph{From the picture to the potential.} The potential defined 
in the next subsection is essentially the function $L$ along the path 
of the control object: a step with $c_1$ changes it by $L(1,0)=-5$, 
and a step with $c_2$ changes it by $L(0,1)=2$. There are only two 
exceptions, because the control object has two cycles which do not 
lead back to the same value of $L$: the way 
$P_z\to R^{\ell'}\to U^{\ell'}\to P_{z'}$ with $L(2,1)=-8$, and a round 
of the end phase with $L(5,11)=-3$. This explains the two additional 
terms in Lemma~\ref{lem:potential}.


\subsection{A Potential}

We assign a \emph{potential} $\pi(X)$ to each object $X$ except $\trap$. 
It is zero for the catalysts, the terminal objects and all units at rest. 
For an unfinished unit it is the negative height of the part of the word 
which has already been processed; for a control object in a round of the 
pass phase it is the height of this part:
\begin{gather*}
\pi(A_{t,j})=-\eta\bigl(\omega_t(1)\cdots\omega_t(j-1)\bigr),\qquad 
\pi(B_{t,j})=-\eta\bigl(\rho(1)\cdots\rho(j-1)\bigr),\qquad \pi(K)=2,\\
\pi(P_z)=0,\qquad \pi(D_{\delta,j})=\eta\bigl(\omega_t(1)\cdots
	\omega_t(j-1)\bigr)\quad \text{for }\delta=(z,t,g,z').
\end{gather*}
The potentials of the other control objects are the following 
(we omit the labels).
\begin{center}
\begin{tabular}{l|ccccc|cc}
\toprule
$X$ & $R$ & $S_i$ & $T_i$ & $U$ & & $V_i$ & $W_i$\\\midrule
$\pi(X)$ & $2$ & $2i-5$ & $22-5i$ & $-3$ & & $2-5i$ & $2i-30$\\
range & $2$ & $-3,\dots,15$ & $17,12,7$ & $-3$ & & $-3,\dots,-23$ & 
$-28,\dots,-8$\\\bottomrule
\end{tabular}
\end{center}
The potential $\pi(C)$ of a configuration $C$ is the sum of the potentials 
of its objects.

\begin{lemma}\label{lem:potential}
Let $C\Step C'$ be a trap-free step in which no catalyst is idle, and 
assume that $C$ and $C'$ contain a control object. Then
\[
\pi(C')-\pi(C)=3e+22d+8s+3r,
\]
where $e=1$ if the control object is not processed, $d=1$ if a deletion 
begins, $s=1$ if a rule $U^\ell\to P_z\cdots$ is applied, $r=1$ if the rule 
$W_{11}\to V_1$ is applied, and $e,d,s,r$ are $0$ otherwise.
\end{lemma}
\begin{proof}
We first list the changes caused by single rules, apart from three 
exceptions.
\begin{center}
\begin{tabular}{lcc}
\toprule
 & applied by $c_1$ & applied by $c_2$\\\midrule
rule for a unit or for $K$ & $-2$ & $+5$\\
rule for the control object & $-5$ & $+2$\\\bottomrule
\end{tabular}
\end{center}
For units this follows from the definition of the height, as 
$\eta(\omega_t)=\eta(\rho)=0$, and it is clear for $K\to\lam$. 
For the control object in a round of the pass phase it holds 
because $c_2$ processes it if the letter is $1$, which changes the 
height by $+2$, and $c_1$ processes it if the letter is $2$, which 
changes the height by $-5$. For the other rules it can be read off 
from the table of potentials; in particular, this is also true for 
$P_z\to R$, $S_{10}\to T_1$, $T_3\to R$, $R\to S_1$, 
$R\to U$, $R\to V_1$ and $V_5\to W_1$.

If $c_1$ processes a unit or $K$ and $c_2$ the control object, 
or conversely, then the sum is $-2+2=0$ or $5-5=0$. If the control 
object is not processed, then the sum is $-2+5=3$. The exceptions 
are the rules $a_t\to K^{10}$ with the change $+20=-2+22$, 
$U\to P_z\cdots$ with the change $+3=-5+8$, and $W_{11}\to V_1$ 
with the change $+5=2+3$.
\end{proof}

\inwords{If both catalysts work, then the potential never decreases, 
and it increases with each irregularity. In a clean configuration it is 
just the potential of the control object. So only few irregularities are 
possible between two clean configurations.}


\subsection{Segments}

\begin{definition}
A \emph{segment} is a trap-free sequence of steps from a clean 
configuration to the next clean configuration such that no catalyst is 
idle in the first step.
\end{definition}
By Lemma~\ref{lem:idle}, no catalyst is idle in any step of a segment, 
because the configurations strictly in between are not clean. 
For a segment from the control object $X$ to the control object $Y$, 
let $e,d,s,r$ now denote the sums over all steps. As units at rest have 
potential zero, Lemma~\ref{lem:potential} yields
\begin{equation}\label{eq:segment}
\pi(Y)-\pi(X)=3e+22d+8s+3r .
\end{equation}

\begin{lemma}\label{lem:nodel}
In a segment which does not start in the end phase, no deletion takes 
place.
\end{lemma}
\begin{proof}
The potentials are between $0$ and $10$ in the pass phase, between 
$-3$ and $17$ in the return phase (including $U$), and at most $-3$ in 
the end phase. So $\pi(Y)-\pi(X)\le17-(-3)=20<22$.
\end{proof}

\begin{lemma}\label{lem:last}
In a segment without deletions, $c_1$ processes the control object in 
the last two steps.
\end{lemma}
\begin{proof}
In the first step one of the two catalysts processes a unit, so the 
segment contains a conversion. All conversions begun in the segment 
are completed in it. Consider the last step in which $c_1$ processes a 
unit. As all words $\omega_t$ and $\rho$ end with $22$, the conversion 
of this unit still needs at least two steps of $c_2$. So at least two steps 
follow, and in all of them $c_1$ processes the control object.
\end{proof}

A computation can also reach clean configurations by steps with an idle 
catalyst. We will see that only the following control objects matter for the 
start of a segment: $P_z$, $R$, $S_1$, $U$, $T_1$, and the objects 
$D_{\delta,4}$. As $\omega_t$ begins with $1112$, $D_{\delta,4}$ is a 
$c_1$-object with potential $6$.

\begin{lemma}\label{lem:segments}
Consider a segment which starts with one of the control objects $P_z$, 
$R^\ell$, $S^\ell_1$, $U^\ell$, $T^\ell_1$ or $D_{\delta,4}$.
\begin{enumerate}[label=(\alph*),nosep]
\item If it starts with $P_z$, then it ends with some $P_{z'}$ without 
leaving the pass phase.

\item If it starts with $R^\ell$, then it ends with $R^\ell$ without leaving 
the return phase.

\item If it starts with $S_1^\ell$, then it ends with $S_1^\ell$, $U^\ell$ or 
$V_1$, and before this end it does not leave the return phase.

\item It cannot start with $U^\ell$, $T^\ell_1$ or $D_{\delta,4}$.
\end{enumerate}
In all cases $e=d=s=r=0$; in particular, the control object is processed 
in every step.
\end{lemma}
\begin{proof}
By Lemma~\ref{lem:nodel}, $d=0$. By Lemma~\ref{lem:last}, the 
control object is processed by $c_1$ in the last two steps. 
As $22$ occurs in $\omega_t$ only at the end, the segment can 
only end with one of the control objects
\[
P_{z'},\quad T_3,\quad R,\quad S_1,\quad U,\quad 
V_1,\dots,V_5,\quad W_1 .
\]
Their potentials are $0$, $7$, $2$, $-3$, $-3$, $-3$, and at most 
$-8$ for $V_2,\dots,V_5,W_1$. By (\ref{eq:segment}), $\pi(Y)-\pi(X)$ 
is not negative. The possible differences are the following.
\begin{center}
\begin{tabular}{l|cccc}
\toprule
start & $Y=P_{z'}$ & $Y=T_3$ & $Y=R$ & $Y\in\{S_1,U,V_1\}$\\
\midrule
$P_z$ & $\mathbf 0$ & $7$ & $2$ & --\\
$D_{\delta,4}$ & -- & $1$ & -- & --\\
$R$ & -- & $5$ & $\mathbf 0$ & --\\
$S_1$, $U$ & $3$ & $10$ & $5$ & $\mathbf 0$\\
$T_1$ & -- & -- & -- & --\\\bottomrule
\end{tabular}
\end{center}
By (\ref{eq:segment}) and $d=0$, the difference has the form 
$3e+8s+3r$. So $1,2,5,7$ and $10$ are impossible. 
The difference $3$ would require $s=0$, but each path of the 
control object from $S_1$ or $U$ to $P_{z'}$ contains a step 
$U\to P_z$, i.e., $s\ge1$. Hence the difference is $0$, and 
$e=s=r=0$.

As $e=0$, the control object is processed in the first step. 
If the segment starts with $U$, then this is a step $U\to P_z$ 
and $s\ge1$, which is impossible. So only the starts $P_z$, $R$ 
and $S_1$ remain, with the ends given in (a), (b) and (c). 
As $s=0$, the control object cannot return from the return phase 
to the pass phase, and it never returns from the end phase; 
as $r=0$, $V_1$ is reached only once. This proves the claims 
on the path. The label does not change within the return phase.
\end{proof}


\subsection{A Round Recognizes the Kind of a Unit}

\begin{lemma}\label{lem:round}
Consider a segment which starts with $\clean{P_z}{\alpha}{\beta}$. 
Then there is a transition $\delta=(z,t,g,z')$ with $\alpha_t\ge1$ such 
that the segment consists of exactly one round for $\delta$ and ends 
with $\clean{P_{z'}}{\alpha-e_t}{\beta+e_t+g}$.
\end{lemma}
\begin{proof}
By Lemma~\ref{lem:segments}, the control object is processed in 
every step and stays in the pass phase. So the other catalyst processes 
a unit in every step. By Lemma~\ref{lem:potential}, the potential is 
constant. It is zero at the beginning. Let the height of an unfinished unit 
be the negative of its potential. So at any time
\begin{equation}\label{eq:sum}
\text{sum of the heights of all unfinished units}=
\pi(\text{control object})\in\{0,\dots,10\}.
\end{equation}

\emph{No conversion $b_t\Rightarrow a_t$ takes place.} 
Such a conversion has the heights $-5,-3,-1,1,\dots,15,10,5$ one 
after another, see Figure~\ref{fig:heights}. In particular, it reaches 
the height $15$, and its height is negative only before that. 
Assume that there are such conversions, and consider the last 
moment at which one of them has height $15$. By (\ref{eq:sum}), 
the heights of all other unfinished units have a sum of at most $-5$, 
so one of them is negative. By (W2), only a conversion 
$b_{t'}\Rightarrow a_{t'}$ which has not reached height $15$ 
yet has a negative height. As it is completed in the segment, 
it reaches height $15$ later, a contradiction.

\emph{One round.} So all unfinished units belong to conversions 
$a_t\Rightarrow b_t$, and by (W2) their heights are positive. 
After the first round of the control object, for a transition 
$\delta=(z,t,g,z')$, the sum in (\ref{eq:sum}) is zero. Hence there is 
no unfinished unit, the configuration is clean, and the segment ends.

\emph{One unit of the kind $t$.} In the $\Lambda$ steps of this round, 
exactly one unit is processed in each step, in the $j$-th step by the 
catalyst $c_i$ with $i=\omega_t(j)$. All conversions which take place 
are begun and completed in the round. By (W1), each of them needs 
$\Lambda$ steps. So there is exactly one, and the order of its steps is 
$\omega_t$. As the words are pairwise different, it is the conversion 
of a unit of the kind $t$.
\end{proof}

\inwords{In the picture of Section~\ref{sec:geometry}, the units have 
to walk the route $\omega_t$. The route $\rho$ of a unit on its way 
back is excluded because it leaves the strip. So the control object 
offers a certain order of free steps. The units are only able to fill the 
whole offer without leaving unfinished work if one unit of the right 
kind takes it.}


\subsection{Pass Phase and Return Phase}

\begin{lemma}\label{lem:pass}
Let $v,g\in\N^{\K}$ with $v\ne0$, and consider a halting computation 
which contains the configuration $\clean{P_{z_0}}{v}{g}$. 
Then there are transitions $(z_{i-1},t_i,g_i,z_i)$, $1\le i\le|v|$, with 
$\sum_ie_{t_i}=v$ and an exit from $z_{|v|}$ to some $\ell'$ such that 
the computation later contains $\clean{R^{\ell'}}{0}{v+g+\sum_ig_i}$. 
In between, no terminal objects are produced.
\end{lemma}
\begin{proof}
By Lemma~\ref{lem:erase}, after each clean configuration before the 
end phase there is another one. As long as units $a_t$ are present, 
no catalyst is idle by Lemma~\ref{lem:idle}, because $P_z$ is a 
$c_2$-object. So Lemma~\ref{lem:round} can be applied $|v|$ times, 
which yields $\clean{P_{z_n}}{0}{\beta}$ with $n=|v|$ and 
$\beta=v+g+\sum_ig_i$. Now $c_1$ is idle, and $c_2$ processes 
$P_{z_n}$. 

Assume that $c_2$ begins a round for a transition $\delta$. 
As $\omega_t$ begins with $1112$, $c_1$ is idle in three steps, and 
$\clean{D_{\delta,4}}{0}{\beta}$ is reached. As $D_{\delta,4}$ is a 
$c_1$-object and $\beta\ne0$, no catalyst is idle in the next step. 
So a segment would have to start with $D_{\delta,4}$, which is 
impossible by Lemma~\ref{lem:segments}. Hence $c_2$ applies a 
rule $P_{z_n}\to R^{\ell'}$ with $(z_n,\ell')\in E_\ell$.
\end{proof}

\begin{lemma}\label{lem:return}
Let $v\in\N^{\K}$ with $v\ne0$, and consider a halting computation 
which contains $\clean{R^\ell}{\alpha}{\beta}$ with $\alpha+\beta=v$. 
If $\ell\ne\ell_h$, then for some start $(z,g,\tau)\in I_\ell$ the computation 
later contains $\clean{P_z}{v}{g}$, and in between exactly the terminal 
objects given by $\tau$ are produced. If $\ell=\ell_h$, then the control 
object later enters the end phase, and no terminal objects are produced 
in between.
\end{lemma}
\begin{proof}
In the return phase there are no deletions by Lemma~\ref{lem:nodel}, 
units are neither added nor removed, and conversions do not change 
the kind of a unit. So for each clean configuration in the return phase, 
the sum of the two vectors is $v$. The following cases are possible.
\begin{itemize}[nosep]
\item $\clean{R^\ell}{\alpha}{\beta}$ with $\beta\ne0$: No catalyst is 
idle, and by Lemma~\ref{lem:segments}(b) the next clean configuration 
again contains $R^\ell$.

\item $\clean{R^\ell}{v}{0}$: The catalyst $c_2$ is idle. The next 
configuration is $\clean{S_1^\ell}{v}{0}$, or $\clean{U^\ell}{v}{0}$ if 
$\ell\neq\ell_h$, or $\clean{V_1}{v}{0}$ if $\ell=\ell_h$.

\item $\clean{S_1^\ell}{\alpha}{\beta}$ with $\alpha\ne0$: 
No catalyst is idle, and by Lemma~\ref{lem:segments}(c) the next 
clean configuration contains $S_1^\ell$, $U^\ell$ or $V_1$.

\item $\clean{S_1^\ell}{0}{v}$: The catalyst $c_1$ is idle in ten steps, 
and $\clean{T_1^\ell}{0}{v}$ is reached. As $T_1^\ell$ is a $c_1$-object 
and $v\neq0$, a segment would have to start here, which is impossible 
by Lemma~\ref{lem:segments}(d).

\item $\clean{U^\ell}{\alpha}{\beta}$ with $\beta\ne0$: 
A segment would have to start here, which is impossible, too.

\item $\clean{U^\ell}{v}{0}$: The catalyst $c_2$ is idle, and $c_1$ 
applies a rule $U^\ell\to P_z\,b^g\,t_1^{\tau_1}\cdots t_k^{\tau_k}$.
\end{itemize}
As the computation is finite, the control object finally leaves the 
return phase, and this is possible only in the ways stated.
\end{proof}

In the return phase, the units need not be converted one after another; 
conversions may overlap, and a unit may even be converted from $a_t$ 
to $b_t$ once more. This is harmless, because the numbers of units of 
each kind do not change, and the next pass phase can begin only when 
all units have the form $a_t$.


\subsection{Proof of Theorem~\ref{thm:sweep}}

\begin{proof}
\emph{Every result of $\Pi$ is a result of $\Sw$.} A halting computation 
on input $m$ starts with the clean configuration $\clean{R^{\ell_0}}{v}{0}$, 
where $v=g_0+\sum_jm_je_{\kappa_j}\ne0$. Assume that it has reached 
a clean configuration $\clean{R^{\ell}}{\alpha}{\beta}$ with $o$ as the 
vector of the numbers of terminal objects, such that $\Sw$ can reach 
$(\ell,\alpha+\beta,o)$. If $\ell\neq\ell_h$, then Lemmas~\ref{lem:return} 
and~\ref{lem:pass} show that the computation reaches a clean 
configuration $\clean{R^{\ell'}}{0}{v'}$ with the output vector $o'$ such 
that $(\ell',v',o')$ results from $(\ell,\alpha+\beta,o)$ by a sweep of $\Sw$. 
As the computation is finite, the label $\ell_h$ is finally reached, and then 
the end phase. In the end phase no terminal objects are produced, and it 
is never left. So the result is $o$ with $(\ell_h,v,o)$ reachable in $\Sw$.

\emph{Every result of $\Sw$ is a result of $\Pi$.} We use the schedule of 
Figure~\ref{fig:schedule}. In each of the following steps, both catalysts 
work, or the idle catalyst can process none of the objects which are not 
consumed. So all steps are maximally parallel.

\begin{enumerate}[label=(\arabic*),nosep]
\item $\clean{R^\ell}{\alpha}{\beta}\Step^{14}
	\clean{R^\ell}{\alpha+e_t}{\beta-e_t}$ if $\beta_t\ge1$.
	
\item $\clean{R^\ell}{v}{0}\Step\clean{U^\ell}{v}{0}\Step
	\clean{P_z}{v}{g}$ for each start $(z,g,\tau)\in I_\ell$, 
	$\ell\neq\ell_h$; $c_2$ is idle.
	
\item $\clean{P_z}{\alpha}{\beta}\Step^{\Lambda}
	\clean{P_{z'}}{\alpha-e_t}{\beta+e_t+g}$ for each transition 
	$(z,t,g,z')$ with $\alpha_t\ge1$.
	
\item $\clean{P_z}{0}{\beta}\Step\clean{R^{\ell'}}{0}{\beta}$ for each 
	exit $(z,\ell')$; $c_1$ is idle.
\item $\clean{R^{\ell_h}}{v}{0}\Step\clean{V_1}{v}{0}$; $c_2$ is idle.

\item $\clean{V_1}{\alpha}{0}\Step^{16}\clean{V_1}{\alpha-e_t}{0}$ 
	if $\alpha_t\ge1$; $c_2$ is idle in the first five steps.
\item $\clean{V_1}{0}{0}\Step c_1c_2$ with terminal objects only; 
	this configuration is halting.
\end{enumerate}
By (1)--(4), each sweep of $\Sw$ is simulated. When $\ell_h$ is 
reached, (1), (5), (6) and (7) lead to a halting configuration.
\end{proof}

This also completes the proof of Theorem~\ref{thm:main}. At the end 
of a halting computation, only the catalysts and the terminal objects 
are left.


\section{Consequences}\label{sec:cons}


\subsection{Functions, Accepting and Generating}

\begin{corollary}\label{cor:cases}
Consider simple purely catalytic P systems with two catalysts, working 
in the maximally parallel derivation mode.

\begin{enumerate}[label=(\alph*),nosep]
\item For every partial recursive function $f:\N^d\to\N^k$ there is such 
a system for which every halting computation on input $m$ has the 
result $f(m)$, and which has a halting computation on $m$ if and only 
if $f(m)$ is defined.
\item $N^dL(RE)=N^dOP_{1,\mathrm{acc}}(\mathrm{pcat}_2,
	\mathrm{max})$ for every $d\ge1$.
\item $PsL(RE)=PsOP_{1,\mathrm{gen}}(\mathrm{pcat}_2,
	\mathrm{max})$.
\end{enumerate}
\end{corollary}

\begin{proof}
(a) The graph of $f$ is recursively enumerable. 

(b) and (c) are the cases $k=0$ and $d=0$ of Theorem~\ref{thm:main}. 
The converse inclusions hold, because the halting computations of a 
P system can be enumerated effectively.
\end{proof}

\begin{corollary}
Two catalysts are optimal in Theorem~\ref{thm:main} and in 
Corollary~\ref{cor:cases}.
\end{corollary}
\begin{proof}
With one catalyst exactly one object is processed in each step, as 
long as an object can be processed, and the objects do not influence 
each other. So a halting computation exists if and only if each object 
of the initial configuration can be processed completely, i.e., derives 
a multiset of objects without rules. Hence the set accepted is empty 
or of the form $\{m\in\N^d\mid m_i=0\text{ for all }i\in J\}$ with some 
$J\subseteq\{1,\dots,d\}$. For example, the set of even numbers is 
not accepted. In the generating case, only semilinear sets are 
obtained \cite{IDE}.
\end{proof}

\begin{corollary}
There is a simple purely catalytic P system with two catalysts 
and one input object for which it is undecidable whether it has a 
halting computation on a given input $m\in\N$.
\end{corollary}
\begin{proof}
Apply Corollary~\ref{cor:cases}(b) to a recursively enumerable set 
$L\subseteq\N$ which is not recursive.
\end{proof}


\subsection{Number of Steps}

\begin{proposition}\label{prop:time}
Let $M$ be a register machine, and let $\Pi$ be the P system obtained 
from it by Proposition~\ref{prop:sweep} and Theorem~\ref{thm:sweep}. 
If $M$ has a halting computation with $N$ steps and the result $o$ on 
an input with sum $|m|$, then $\Pi$ has a halting computation on this 
input with the result $o$ and at most
\[
C\,(N+1)\,(|m|+N+1)
\]
steps, where the constant $C$ depends only on the number of registers 
of~$M$.
\end{proposition}
\begin{proof}
After $i$ sweeps there are at most $|m|+1+i$ units, since each
instruction adds at most one. With the schedule (1)--(4), a sweep
starting with $v$ units takes at most $(14+\Lambda)v+3$ steps.
The final return and erasure take at most $30v+2$ steps by (1)
and (5)--(7). Summing over the $N$ instructions and the final
phase gives the stated bound. By Lemma~\ref{lem:words} we may
choose $\Lambda$ as a function of the number of kinds alone.
\end{proof}


\subsection{An Example: Doubling}

Consider the machine with one working register, numbered $1$, one output
register $O_1$, and the instructions
\[
\ell_0:(\SUB(1),\ell_1,\ell_h),\qquad \ell_1:(\OUT(1),\ell_2),\qquad 
\ell_2:(\OUT(1),\ell_0),\qquad \ell_h:\mathrm{HALT},
\]
which computes $f(m)=2m$. The kinds are $0$, $1^+$ and $1^-$. 
For the input $1$, the units change as follows; we list the units at the 
beginning of each sweep.
\begin{center}
\begin{tabular}{lcl}
\toprule
label & units & sweep\\
\midrule
$\ell_0$ & $0,\,1^+$ & one more $1^+$ than $1^-$: add $1^-$\\
$\ell_1$ & $0,\,1^+,\,1^-$ & produce $t_1$\\
$\ell_2$ & $0,\,1^+,\,1^-$ & produce $t_1$\\
$\ell_0$ & $0,\,1^+,\,1^-$ & as many $1^+$ as $1^-$: 
	continue with $\ell_h$\\
$\ell_h$ & $0,\,1^+,\,1^-$ & delete all units; result $2$\\
\bottomrule
\end{tabular}
\end{center}

Suppose the first sweep guesses that register $1$ is empty. The
comparison automaton can read $1^+$ only by moving to $\hat z$,
whose sole transition requires a $1^-$. There is no such unit.
If the automaton takes the exit from $z$ before reading $1^+$,
one of the original units remains unread. Lemma~\ref{lem:pass}
requires a halting computation to complete a round for every original
unit and then take an exit. Neither choice can lead to halting.


\section{Concluding Remarks}\label{sec:concl}


Simple purely catalytic P systems with two catalysts can compute every 
recursively enumerable relation on vectors of natural numbers, for any 
numbers of inputs and outputs. In particular, the number of catalysts 
needed for accepting vectors does not depend on their dimension.

\paragraph{Non-determinism.} Our systems are non-deterministic, even if 
they simulate a deterministic register machine: they guess the outcome 
of a zero test, and the order in which the units are processed. 
This cannot be avoided completely, as deterministic catalytic systems 
are not universal~\cite{IY}.

\paragraph{Other derivation modes.} In the configuration 
$\clean{P_z}{0}{\beta}$ with $\beta\neq0$, the step to $R^{\ell'}$ applies 
one rule, whereas processing a unit $b_t$ and sending $P_z$ into the 
trap would apply two rules. So the construction does not work for the 
mode \emph{maxrules}, in which the number of applied rules has to be 
maximal.

\paragraph{Size.} We have not made further attempts to minimize the 
number of objects and rules. The length of the words grows only 
logarithmically with the number of kinds, but every transition of an 
automaton needs its own round of the control object.


\subsection*{AI use declaration}

The AI model Claude Opus 5.6 (Anthropic) was used in an iterative, 
human-guided dialogue to obtain the main construction and its proof. 
In addition, ChatGPT (OpenAI, GPT-6.2, High reasoning effort) was 
used to check the validity of the construction and to check the proof;  
in particular, it added the geometric representations of the routes 
described in the proof. The authors added the necessary text to make 
the paper self-contained as well as checked the ideas and the 
mathematics and the arguments in the proofs, and therefore assume 
full responsibility for the correctness of the results.



\newpage
\appendix
\renewcommand{\sectionprefix}{Appendix~}
\section{The Technique: Powers of Two}\label{app:powers}

In this appendix we describe a system $\Pi_2$ which generates 
$\{2^n\mid n\ge0\}$. It already contains all ideas of the construction in 
Appendix~\ref{app:rm}.

\subsection{Units and Their Conversion}

A number $v\ge1$ is represented by $v$ \emph{units}. 
A unit at rest has the form $a$ or $b$. The object $a$ can be processed 
only by $c_1$, and $b$ only by $c_2$. Three things can happen to a unit.
\begin{align*}
\text{Conversion } a\Rightarrow b:\quad & 
c_1: a\to A_2\to A_3\to A_4\to A_5\to E_1, &&c_2: E_1\to E_2\to b;\\
\text{Conversion } b\Rightarrow a:\quad & c_2: b\to F_1, \quad 
c_1: F_1\to\dots\to F_{10}\to G_1, &&c_2: G_1\to G_2\to G_3\to a;\\
\text{Deletion}:\quad & c_1: a\to t\,K^{10}, \quad c_1: K\to\lam.
\end{align*}
Here $t$ is terminal. A unit is always in one of the forms
$a,b,A_i,E_i,F_i,G_i$ until its deletion begins. The chain lengths in
Table~\ref{tab:app-cost} specify how many steps each catalyst spends on a unit.

\begin{table}[ht]
\centering
\begin{tabular}{lccc}
\toprule
 & steps of $c_1$ & steps of $c_2$ & steps of $c_2$ after the last step of $c_1$\\
\midrule
conversion $a\Rightarrow b$ & 5 & 2 & 2\\
conversion $b\Rightarrow a$ & 10 & 4 & 3\\
deletion of $a$ & 11 & 0 & --\\
\bottomrule
\end{tabular}
\caption{Costs of a unit. Both conversions have the ratio $5:2$.}\label{tab:app-cost}
\end{table}

\subsection{The Control Object}

There is a single control object until it is erased. Its rules give the
following schedule for the intended computation.
\begin{description}[style=nextline,leftmargin=1.5em,itemsep=2pt]
\item[Pass phase: convert one $a$ into $b$ per round, and add one more $b$.]
$c_2: P_1\to\dots\to P_5\to Q_1$, \quad $c_1: Q_1\to Q_2$, 
\quad $c_1: Q_2\to P_1\,b$;\qquad exit: $c_2: P_1\to R$.
\item[Return phase: convert one $b$ back into $a$ per round.]
$c_1: R\to S_1$, \quad $c_2: S_1\to\dots\to S_{10}\to T_1$, 
\quad $c_1: T_1\to T_2\to T_3\to R$;\\ exits: $c_1: R\to U$, \ 
$c_1: U\to P_1$ \ and \ $c_1: R\to V_1$.
\item[End phase: delete one $a$ per round.]
$c_1: V_1\to\dots\to V_5\to W_1$, \quad $c_2: 
W_1\to\dots\to W_{11}\to V_1$;\qquad exit: $c_1: V_1\to\lam$.
\end{description}

\subsection{Traps}

Every object except $a$, $b$ and $t$ now has rules for exactly one catalyst, 
its \emph{proper} catalyst. We speak of \emph{$c_1$-objects} and 
\emph{$c_2$-objects}. For every such object $X$ we add the \emph{trap rule} 
$c: X\to\trap$, where $c$ is the other catalyst, and we add 
$c_1:\trap\to\trap$ and $c_2:\trap\to\trap$. A computation in which 
$\trap$ appears never halts.

In a trap-free step, maximality therefore constrains an idle catalyst
even if its only rule on an unused object would produce $\trap$.

The initial configuration of $\Pi_2$ is $c_1\,c_2\,R\,a$, i.e., the return phase with 
$v=1$. Table~\ref{tab:app-objects} summarizes the objects.

\begin{table}[ht]
\centering\small
\begin{tabular}{lll}
\toprule
objects & proper catalyst & meaning\\
\midrule
$a$; \ $b$ & $c_1$; \ $c_2$ \ (no trap rules) & units at rest\\
$A_2,\dots,A_5$; \ $E_1,E_2$ & $c_1$; \ $c_2$ & unit during the conversion 
$a\Rightarrow b$\\
$F_1,\dots,F_{10}$; \ $G_1,G_2,G_3$ & $c_1$; \ $c_2$ & unit during the 
conversion $b\Rightarrow a$\\
$K$ & $c_1$ & remainder of a deleted unit\\
\midrule
$Q_1,Q_2$; \ $P_1,\dots,P_5$ & $c_1$; \ $c_2$ & control object, pass phase\\
$R,T_1,T_2,T_3,U$; \ $S_1,\dots,S_{10}$ & $c_1$; \ $c_2$ & control object, 
return phase\\
$V_1,\dots,V_5$; \ $W_1,\dots,W_{11}$ & $c_1$; \ $c_2$ & control object, 
end phase\\
\midrule
$t$; \ $\trap$ & none; \ both & terminal object; \ trap\\
\bottomrule
\end{tabular}
\caption{The objects of $\Pi_2$.}\label{tab:app-objects}
\end{table}

\subsection{The Intended Computation}

\begin{figure}[ht]
\centering
\begin{tikzpicture}[x=5.6mm,y=5.6mm,font=\footnotesize]
\newcommand{\blk}[5]{\fill[#1] (#2,#4) rectangle (#3,#4+1); 
\draw (#2,#4) rectangle (#3,#4+1); \node at ({(#2+#3)/2},#4+0.5) {#5};}
\newcommand{\rowlab}[2]{\node[left] at (0,#1+0.5) {#2};}
\node[anchor=west] at (-1,11.55) {\textbf{Pass phase}, one round, 
7 steps};
\rowlab{10}{$c_1$}\rowlab{9}{$c_2$}
\blk{unitblue}{0}{5}{10}{$a,A_2,\dots,A_5$}\blk{controlgold}{5}{7}{10}{$Q_1,Q_2$}
\blk{controlgold}{0}{5}{9}{$P_1,\dots,P_5$}\blk{unitblue}{5}{7}{9}{$E_1,E_2$}
\node[anchor=west] at (-1,7.55) {\textbf{Return phase}, one round, 
14 steps};
\rowlab{6}{$c_1$}\rowlab{5}{$c_2$}
\blk{controlgold}{0}{1}{6}{$R$}\blk{unitblue}{1}{11}{6}{$F_1,
\dots,F_{10}$}\blk{controlgold}{11}{14}{6}{$T_1,T_2,T_3$}
\blk{unitblue}{0}{1}{5}{$b$}\blk{controlgold}{1}{11}{5}{$S_1,
\dots,S_{10}$}\blk{unitblue}{11}{14}{5}{$G_1,G_2,G_3$}
\node[anchor=west] at (-1,3.55) {\textbf{End phase}, 
one round, 16 steps};
\rowlab{2}{$c_1$}\rowlab{1}{$c_2$}
\blk{controlgold}{0}{5}{2}{$V_1,\dots,V_5$}\blk{unitblue}{5}{16}{2}{$a$, 
then $K$ ten times}
\draw[dashed] (0,1) rectangle (5,2); \node at (2.5,1.5) {idle};
\blk{controlgold}{5}{16}{1}{$W_1,\dots,W_{11}$}
\blk{controlgold}{16}{17}{10}{}\node[right] at (17.1,10.5) {control object};
\blk{unitblue}{16}{17}{8.6}{}\node[right] at (17.1,9.1) {unit};
\end{tikzpicture}
\caption{The intended schedule. Each block shows the objects 
which the catalyst processes, one per step.}\label{fig:app-schedule}
\end{figure}
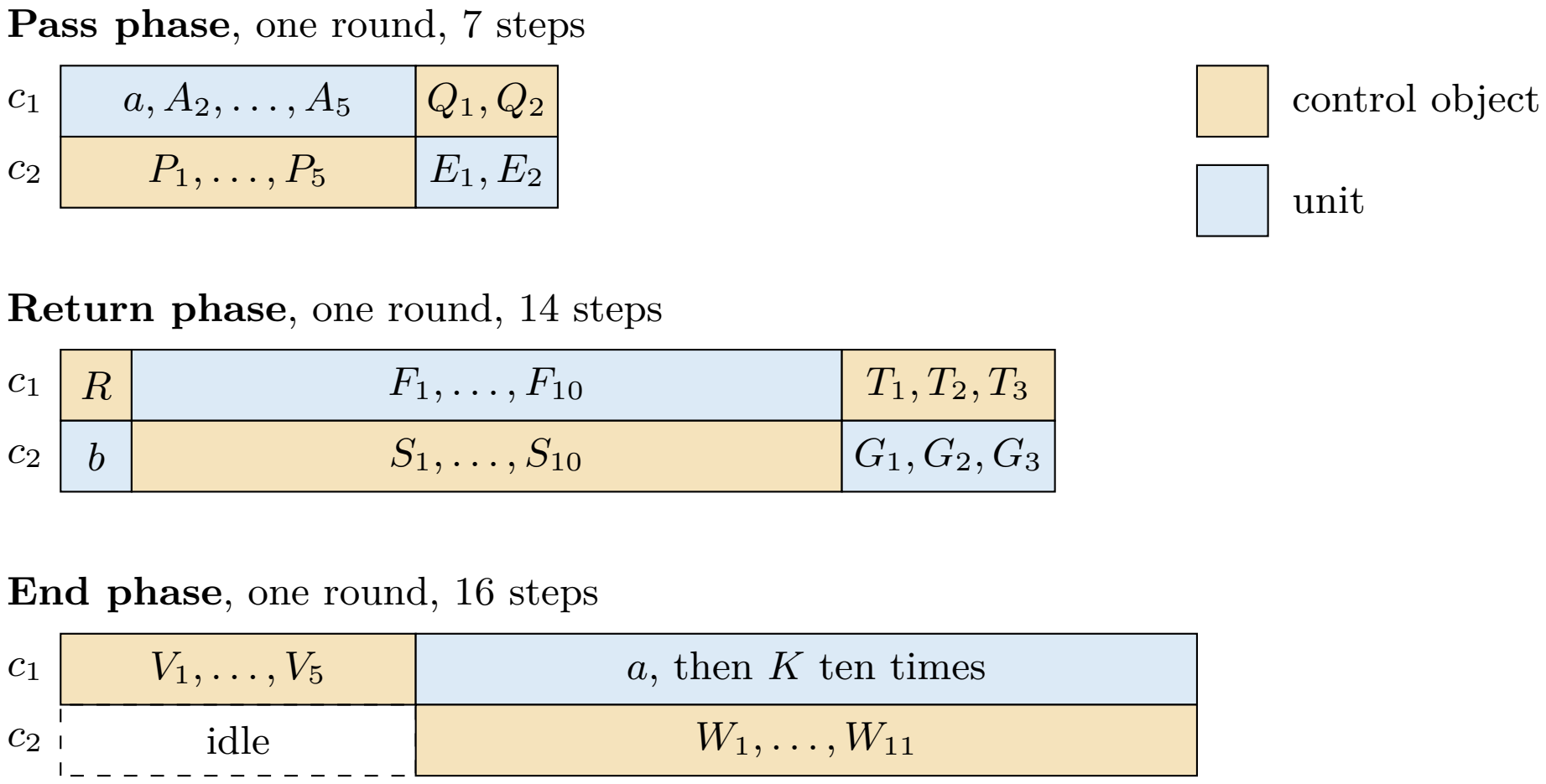

Figure~\ref{fig:app-schedule} traces one intended round of each phase.
Both catalysts work throughout each pass round and each return round.
The individual steps that change phase can leave one catalyst idle.

\begin{example}\label{ex:app-two}
The result $2$ is generated as follows; $\Step^n$ denotes $n$ 
steps, and the catalysts are omitted.
\begin{align*}
R\,a&\Step U\,a\Step P_1\,a\Step^{7}P_1\,b^2\Step R\,
b^2\Step^{14}R\,a\,b\Step^{14}R\,a^2\\
&\Step V_1\,a^2\Step^{16}V_1\,a\,t\Step^{16}V_1\,t^2\Step t^2
\end{align*}
In the step $P_1\,b^2\Step R\,b^2$ the catalyst $c_1$ is idle. 
This is possible, because $c_1$ can process neither $b$ nor, 
as $c_2$ takes it, $P_1$. So this step tests that no $a$ is left. 
Similarly, in the steps $R\,a\Step U\,a\Step P_1\,a$ the catalyst 
$c_2$ is idle, and no $b$ is left.
\end{example}

Along this schedule a pass takes $a^v$ to $b^{2v}$, the return takes
$b^{2v}$ to $a^{2v}$, and the end phase takes $a^v$ to $t^v$.

\subsection{Which Other Computations Can Halt?}\label{app:cheat}

Suppose we start with all units at rest and no $K$ present. Consider
the first later configuration with the same two properties.
Assume the control object is still present and both catalysts work at every
step of this interval. Give the control object a balance of $+2$ each time
$c_2$ processes it and $-5$ each time $c_1$ processes it. A pass round
has balance $5\cdot2-2\cdot5=0$, as does a return round with ten
$c_2$-steps and four $c_1$-steps.

The conversion chains explain this choice of weights. Both conversions
cost the catalysts time in the ratio $5:2$. Once all conversions in
the interval are complete, their contributions cancel, exactly as in 
the derivation of (\ref{eq:geo}) in Section~\ref{sec:geometry}. 
What remains is
\[
  \beta=3e+22d,
\]
where $e$ counts steps in which the control object waits and $d$ counts
deletions. For example, a single deletion requires a balance of at
least $22$, whereas a control path starting outside the end phase can
accumulate at most $20$ before the next clean configuration.

The balance alone cannot distinguish the two directions of conversion.
Their last steps do distinguish them. After $c_1$ finishes work on a
unit, a forward conversion needs two further $c_2$-steps and a reverse
conversion needs three. A pass round leaves exactly two such steps.
This difference is the reason why a pass round on a halting 
computation converts exactly one $a$ to $b$.


\newpage
\section{Simulating Register Machines}\label{app:rm}

In this appendix we construct, for every register machine $M$ as in 
Proposition~\ref{prop:gen}, a simple purely catalytic P system $\Pi$ with 
two catalysts which generates exactly the set of vectors generated by $M$.

Let $M$ be a register machine with $k+2$ registers and without input 
as in Proposition~\ref{prop:gen}, with the set of labels $B$, the initial 
label $\ell_0$ and the final label $\ell_h$. The registers $1$ and $2$ are the 
working registers, and the registers $3,\dots,k+2$ are the output 
registers. Let $p_1=2$ and $p_2=3$. 
The contents $n_1,n_2$ of the working registers are encoded by a number
\[
v=2^{n_1}\,3^{n_2}\,5^{z},
\]
where $z$ counts the working-register decrements performed so far.
Register contents are read from the exponents of $2$ and $3$ alone.
The terminal objects $t_1,\dots,t_k$ record the output registers, where
$t_{r-2}$ belongs to register $r$.
The instructions act as follows.

\begin{center}
\begin{tabular}{ll}
\toprule
instruction & operation on $v$\\
\midrule
increment a working register $r$ & $v\mapsto p_r\,v$\\
increment an output register $r$ & $v\mapsto v$, produce $t_{r-2}$\\
decrement a working register $r$ & check that $p_r$ divides $v$; \ 
$v\mapsto \frac{5}{p_r}\,v$\\
find that a working register $r$ is empty & check that $p_r$ does 
not divide $v$; \ $v\mapsto v$\\
\bottomrule
\end{tabular}
\end{center}

The factor for a decrement is $\frac52$ or $\frac53$ instead of 
$\frac12$ or $\frac13$, because units cannot be removed before 
the end phase. This is the purpose of the prime factor $5$.

\subsection{The System \texorpdfstring{$\Pi$}{Pi}}

The units, their conversions and the phases are the same as in 
Appendix~\ref{app:powers}. There are only the following differences.
\begin{enumerate}[label=(\roman*),itemsep=2pt]
\item The deletion is $c_1: a\to K^{10}$, without a terminal object.

\item The control objects carry labels. The objects $R^\ell,S_i^\ell,T_i^\ell$ 
exist for each $\ell\in B$, and $U^\ell$ exists for each $\ell\in B\setminus\{\ell_h\}$. 
The label does not change during the return phase.

\item From $R^\ell$ the control object can go to $U^\ell$ if $\ell\ne \ell_h$, and to 
$V_1$ only if $\ell=\ell_h$.

\item The objects of the pass phase carry \emph{pass labels} $\sigma$. 
The rules of the pass phase are
\begin{gather*}
c_2: P^\sigma_1\to\dots\to P^\sigma_5\to Q^\sigma_1,\qquad 
c_1: Q^\sigma_1\to Q^\sigma_2,\qquad c_1: 
Q^\sigma_2\to P^{\nxt(\sigma)}_1\,b^{\add(\sigma)},\\
c_2: P^\sigma_1\to R^{\ell'}\quad\text{for each } \ell'\in\exits(\sigma),
\end{gather*}
where $\nxt(\sigma)$ is a pass label, $\add(\sigma)\in\N$ and 
$\exits(\sigma)\subseteq B$, see Table~\ref{tab:app-instr}. 
If $\exits(\sigma)=\emptyset$, then the pass phase cannot be left 
with this label.

\item An instruction $\ell\ne \ell_h$ is started by $c_1: U^\ell\to 
P_1^\sigma\,\tau_\ell$ for each initial pass label $\sigma$ of $\ell$, 
where $\tau_\ell=t_{r-2}$ if $\ell$ increments an output register $r$, and 
$\tau_\ell=\lam$ otherwise.
\end{enumerate}

The trap rules are defined as before. The initial configuration is 
$c_1\,c_2\,R^{\ell_0}\,a$, which represents $v=1$.

\begin{table}[H]
\centering\small
\begin{tabular}{@{}lllll@{}}
\toprule
instruction $\ell$ & pass labels (initial: $j=0$) & $\nxt$ & $\add$ & 
$\exits$\\
\midrule
$(\ADD(r),q,s)$, $r\le 2$ & $\ell$ & $\ell$ & $p_r-1$ & $\{q,s\}$\\[2pt]
$(\ADD(r),q,s)$, $r\ge 3$ & $\ell$ & $\ell$ & $0$ & $\{q,s\}$\\[2pt]
$(\SUB(r),q,s)$ & $(\ell,+,j)$, $0\le j<p_r$ & $(\ell,+,j')$ & $5-p_r$ if 
$j=p_r-1$, & $\{q\}$ if $j=0$,\\
 & & & $0$ otherwise & $\emptyset$ otherwise\\[2pt]
 & $(\ell,0,j)$, $0\le j<p_r$ & $(\ell,0,j')$ & $0$ & $\{s\}$ if $j\ne 0$,\\
 & & & & $\emptyset$ if $j=0$\\
\bottomrule
\end{tabular}
\caption{Pass labels; $j'=(j+1)\bmod p_r$. The label $(\ell,+,0)$ 
stands for the guess that register $r$ is not empty, and $(\ell,0,0)$ 
for the guess that it is empty.}\label{tab:app-instr}
\end{table}

\begin{example}\label{ex:app-sub}
Let $\ell:(\SUB(1),q,s)$, with both working registers equal to $1$
and $z=0$, so $v=6$. With the correct guess $(\ell,+,0)$, six rounds are
performed with $j=0,1,0,1,0,1$. In every second round $5-2=3$ further objects $b$
are added. This yields $6+3\cdot3=15=3\cdot5$ objects $b$, and the 
label is $(\ell,+,0)$ again, so the exit to $R^q$ is open. The number $15$ 
encodes $n_1=0$ and $n_2=1$.

With the zero guess, the six intended rounds leave the control object at
$P_1^{(\ell,0,0)}$. The residue is zero, so there is no exit to $R^s$.
It can be shown that no scheduling of the units on this branch can 
yield a halting computation.
\end{example}

\end{document}